\documentclass{raa}
\usepackage{graphicx}
\usepackage{natbib}
\usepackage{amssymb,amsmath}
\usepackage{fontspec}
\IfFileExists{texgyretermes-regular.otf}{
  \setmainfont{texgyretermes-regular.otf}[BoldFont=texgyretermes-bold.otf,ItalicFont=texgyretermes-italic.otf,BoldItalicFont=texgyretermes-bolditalic.otf]
}{\IfFontExistsTF{Times New Roman}{\setmainfont{Times New Roman}}{}}
\IfFontExistsTF{FandolSong-Regular.otf}{
  \newfontfamily\cjkfont{FandolSong-Regular.otf}[BoldFont=FandolHei-Regular.otf,ItalicFont=FandolKai-Regular.otf]
}{\newfontfamily\cjkfont{SN185Chinese-Regular.ttf}[Path=fonts/]}
\newfontfamily\rareCJKfont{SN185Chinese-Regular.ttf}[Path=fonts/]
\newcommand{\zh}[1]{{\cjkfont\XeTeXlinebreaklocale "zh"\XeTeXlinebreakskip=0pt plus 1pt #1}}
\bibpunct{(}{)}{;}{a}{}{,}
\usepackage[unicode,hidelinks]{hyperref}
\hypersetup{pdftitle={New Analysis of the Guest Star 185 CE: (Super)nova or Comet?},pdfauthor={Boshun Yang; Susanne M Hoffmann}}
\begin{document}
\date{}
\title{New Analysis of the Guest Star 185 CE: (Super)nova or Comet?}
\noindent\begin{minipage}[c][40pt][t]{\linewidth}
\small\noindent Author manuscript accepted for publication in \textit{Research in Astronomy and Astrophysics}
\end{minipage}
\setcounter{page}{1}
\author{Boshun Yang\inst{1}\thanks{Corresponding author: \href{mailto:bsyang@ustc.edu.cn}{bsyang@ustc.edu.cn}.}
\and Susanne M Hoffmann\inst{2}}
\institute{University of Science and Technology of China, No. 96 Jinzhai Road,
Hefei 230026, People's Republic of China; \email{bsyang@ustc.edu.cn}
\and Free University Berlin, Otto-von-Simson-Str. 7, 14195 Berlin, Germany}
\authorrunning{B. Yang \& S. M. Hoffmann}
\titlerunning{The Guest Star of 185 CE: (Super)nova or Comet?}

\abstract{The nature of the guest star recorded near the Chinese asterism Nanmen in 185 CE and its association with the supernova remnant RCW 86 remain disputed. We reassess the record using early astrological terminology, newly studied star catalog data, seasonal sky descriptions, and naked-eye visibility simulations. The phrase ``chu Nanmen zhong'' should be translated as `appeared within (the area of) Nanmen' and does not establish motion; the terms xi and nu do not specify fixed brightness levels, and the comparison `as large as half a mat' does not distinguish a comet from a supernova.
We favor the interpretation of an extraordinarily bright stellar transient over a comet. A sequential reading of the descriptions allows the brightness maximum significantly after the discovery date on 185 December 7. Together with the date of disappearance in early July 186 CE and the absence of strong nova candidates, this suggests a supernova rather than a nova. The date of disappearance allows both the Type II-L and Type Ia supernova. Catalog variants and seasonal reconstructions favor $\alpha$ and $\beta$ Cen as the members of Nanmen, placing RCW 86 within the relevant region.
}
\maketitle

\section{Introduction}
\label{sec:introduction}

In 185 CE, Chinese observers recorded a guest star near Nanmen, the `Southern Gate' asterism. In historical Chinese astronomy, a guest star was a newly appearing celestial object; the designation does not by itself identify a nova, supernova, or comet. The surviving account occurs in the third astronomical treatise of the \textit{Hou Han Shu} (\textit{Book of the Later Han}), numbered Treatise 12. The treatises derive from Sima Biao's (240\ensuremath{\sim}306 CE) third-century \textit{Xu Han shu} (\textit{Continuation of the Book of the Han}). The record reads:

\begin{quote}
\zh{中平二年十月癸亥}\zh{，}\zh{客星出南門中}\zh{，}\zh{大如半筵}\zh{，}\zh{五色}\zh{，}\zh{喜}\zh{、}\zh{怒}\zh{、}\zh{稍小}\zh{，}\zh{至後年六月消}\zh{。}
\end{quote}

\begin{quote}
On the guihai day of the tenth month in the second year of the Zhongping reign period, a guest star `chu Nanmen zhong' (appeared within [the area of] Nanmen), as large as half a mat, [displaying] five colors; [it was] xi (`joyful'), nu (`angry'), and gradually became smaller. It disappeared in the sixth lunar month of hounian.
\end{quote}

We supplied a new punctuation above for discussion. The discovery date corresponds to 185 December 7. Here guihai is the name of a day in the Chinese 60-day calendrical cycle, and Zhongping is an imperial reign-period designation. We retain the words xi, nu, and hounian in the initial translation because their meanings are central to the argument below. All converted common era calendar dates in this paper are Julian.

Since the compilations of historical nova records by \citet{Xi1955} and \citet{XiBo1965}, this event has occupied a prominent place in studies of historical novae and supernovae. The main arguments for a supernova are the absence of an explicit report of motion and the long visibility interval, obtained by interpreting hounian as the year after next and placing disappearance in 187 CE. \citet{Clark1977} and \citet{Stephenson2002} supported this interpretation and associated the event with the supernova remnant RCW 86.

\citet{Huang1989} and \citet{Chin1994} challenged this identification through a detailed textual analysis. They interpreted `chu', conventionally translated as `appeared,' in a technical sense as `to depart before the proper time,' and inferred that the guest star passed through and left Nanmen. They also treated `half a mat' as evidence for a large angular extent and interpreted hounian as the following year, reducing the visibility interval to approximately eight months. Together with their readings of xi and nu, their identifications of the stars of Nanmen, and their assessment of observing conditions, these arguments led them to interpret this guest star as a comet. \citet{Schaefer1995} subsequently suggested that the surviving account combined a nova and a comet into a single record. \citet{ZhaoShi2002} and \citet{Zhao2006} questioned both some of the lexical arguments for a comet and the proposed combination of two events. These disagreements make the source and context of the disputed terminology essential to any physical interpretation.

We first examine the expressions `chu Nanmen zhong,' xi, nu, and `as large as half a mat,' distinguishing the record's information from later interpretations. We then reconstruct Nanmen using star catalogs and seasonal sky descriptions. Finally, we evaluate the naked-eye visibility of an object in the direction of RCW 86 for alternative dates near its reported disappearance and compare the resulting limits with an ordinary Type Ia supernova light curve. This approach tests both the textual basis of the comet interpretation and the consistency of the proposed supernova-remnant association.

\section{Interpreting Chu Nanmen Zhong and the Question of Motion}
\label{sec:motion}

The phrase ``chu Nanmen zhong'' (\zh{出南門中}) is usually understood as ``appeared within Nanmen.'' \citet{Huang1989} and \citet{Chin1994}, however, drew on the \textit{Lingtai Miyuan} (Secret Garden of the Numinous Terrace) and \textit{Guanxiang Wanzhan} (Observing Celestial Phenomena and Examining Prognostications) to interpret chu as ``departing before it ought to depart.'' They also interpreted zhong from passages concerning east--west alignment and passage between stars without encroaching upon them. On this basis, they inferred that the guest star moved and placed it precisely midway between the two stars of Nanmen. Assessing this interpretation requires attention to both the dates of the cited texts and the original contexts of their technical vocabulary.

The surviving \textit{Lingtai Miyuan} cannot be treated as an intact copy of the sixth-century work attributed to Yu Jicai. \citet{Yang2025} and \citet{Zhang2026} argue that the extant \textit{Lingtai Miyuan} derives from the eleventh-century \textit{Da Song Tianwen Shu} (Great Song Book of Astronomy) and contains copying errors and omissions. Its definitions therefore require textual criticism before they can be applied to an Eastern Han record. Related definitions also occur in the \textit{Yisi Zhan} (Yisi Divination Manual), compiled by Li Chunfeng in the seventh century. This earlier witness provides a better basis for establishing their original scope.

In juan 3, section 16, ``Zhanli'' (``Rules of Prognostication''), the \textit{Yisi Zhan} defines chu as ``departing before it ought to depart,'' confirming that the word could have a specialized meaning relating to celestial motion. The passage, however, classifies it among departures from the expected behavior of the five naked-eye planets and gives their normal rates of motion for comparison. It further states that chu ``belongs to omens of blessing and virtue [fude]; when [a planet associated with] blessing and virtue departs, this signifies the loss of what is favorable.'' We therefore interpret the objects described by this technical use of chu as the planets associated with fude, namely Jupiter and Saturn, which were regarded as auspicious planets. In this technical sense, the term should not be applied to comets.

Interpreting zhong also requires distinguishing separate entries in the texts. The Song-period \textit{Da Song Tianwen Shu} states: ``Zhong means that a planet in its course is aligned in east--west direction with another object (which means have the same RA); jing means that it passes between [the stars] without encroaching upon any.'' Juan 3 of the Yisi Zhan likewise defines zhong as ``a star in its course being aligned in east--west direction'' and jing as ``passing between [the stars] without encroaching upon any.'' Both works treat zhong (\zh{中}) and jing (\zh{經}) as distinct terms. The definition concerning passage between stars should therefore not be incorporated into the entry for zhong and then used to infer motion of the guest star. Nor does it directly establish that zhong denotes the exact geometric midpoint between the two stars of Nanmen.

We consequently read chu and zhong in the 185 CE entry as ordinary words rather than as these specialized terms. The interpretation ``appeared in the region of Nanmen'' suits better the context of the guest-star report. The phrase supplies no identifiable displacement and does not confine the object to the exact midpoint between the two constituent stars.

\section{Position: Reconstructing the Asterism Nanmen}
\label{sec:nanmen}

Location is one of the most important clues in the 185 CE record, but its precision depends on identifying the stars that constituted Nanmen at that time. The earliest identification is $\alpha$ and $\beta$ Cen \citep{RufusChao1944,rufusTien1945,Clark1977,Stephenson2002}.

\citet{Huang1989} and \citet{Chin1994} noted inconsistencies among later charts and catalogs. Using the Song-period Huangyou star catalog and the Shi-school catalog preserved in the \textit{Kaiyuan Zhanjing} (Kaiyuan Treatise on Celestial Divination), they identified the right-hand star of Nanmen with $\xi^{2}$ Cen and proposed alternative combinations. These discrepancies show why later depictions cannot simply replace Han-period Nanmen: the identification must be tested against evidence closer to the date of the observation.

The membership of Chinese asterisms could change over time (\citealp{Pan2009}; \citealp{Yang2023}). A reconstruction for the Han period should therefore prioritize Han texts and later works that preserve early material. Han sources describe Nanmen as two ``large stars,'' a designation that does not fit particularly well with $\xi^{2}$ Cen at approximately magnitude 4.3. Drawing on the \textit{Xia Xiaozheng} (Lesser Calendar of Xia) and other sources, \citet{Zhao2006} argued that the two stars should be relatively bright, visually close, similar in brightness, and at comparable altitudes when near the southern meridian. These criteria favored $\alpha$ and $\beta$ Cen. They provide useful tests of alternative identifications, although they do not by themselves uniquely determine the pair.

The Shi-school star catalog preserved in Hao Jing's thirteenth-century \textit{Xu Houhan Shu} (Continuation of the History of the Later Han) supplies additional evidence for textual comparison. This is a different work from Sima Biao's \textit{Xu Han Shu}, cited above as the source of the 185 CE report. Hao Jing's work transmits coordinates inherited from Han dynasty star catalog tradition that can be compared with those recorded in the \textit{Kaiyuan Zhanjing}. In particular, the two works give substantially different coordinates for the ``right-hand star of Nanmen,'' allowing previous identifications to be reconsidered (\citealp{YangChu2025}).

\begin{figure}[tbp]
\centering
\includegraphics[width=0.88\linewidth,height=0.76\textheight,keepaspectratio]{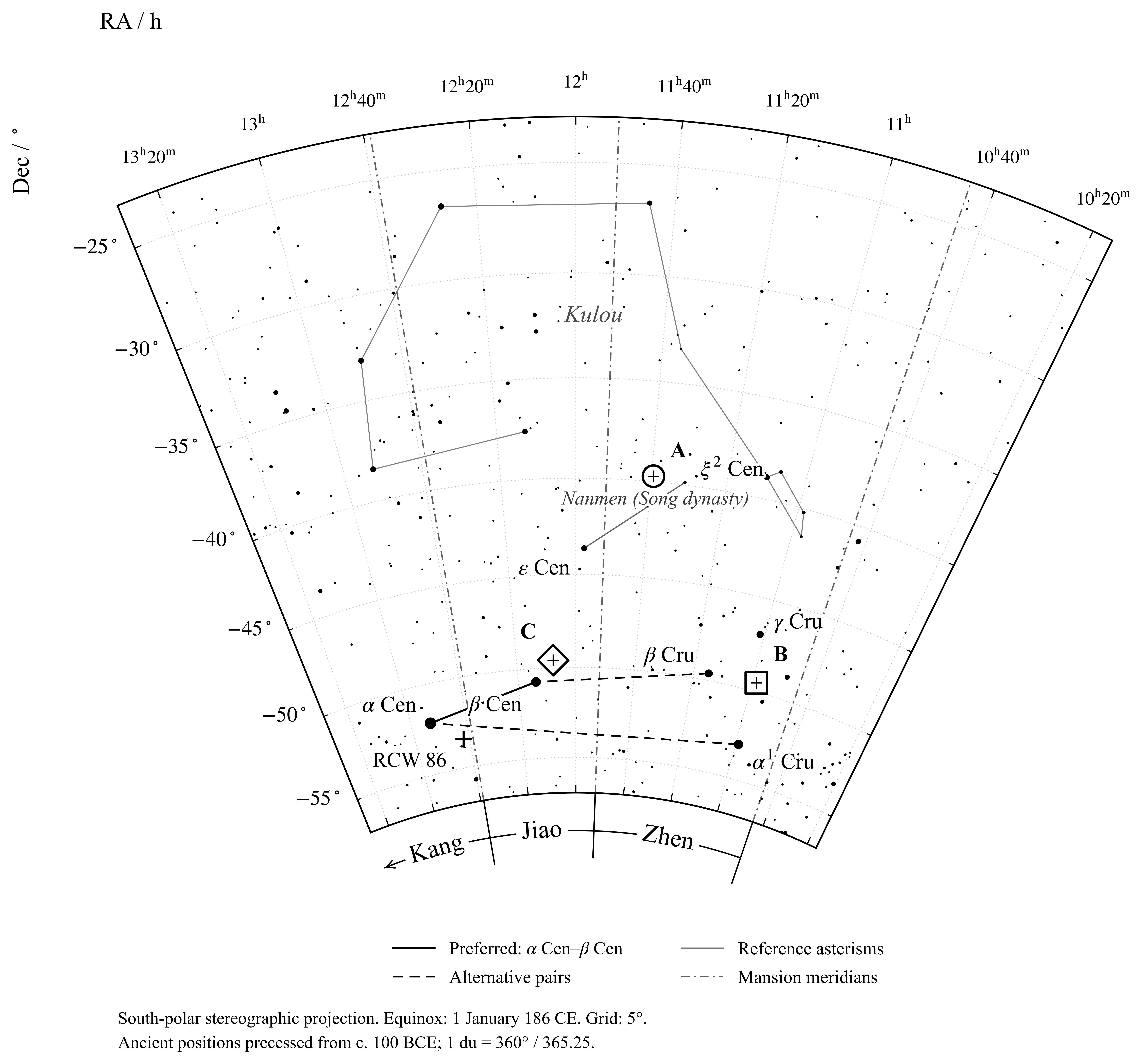}
\caption{Reconstruction of Han-period Nanmen and neighboring asterisms. A and B mark the reconstructed positions of Nanmen's right-hand star from the coordinates in the \textit{Kaiyuan Zhanjing} and \textit{Xu Hou Han Shu}, respectively. C marks the position obtained by emending the latter text's ``4 du in Zhen'' to ``4 du in Jiao.'' The solid line joins the preferred pair, $\alpha$ and $\beta$ Cen; dashed lines show alternative pairs. The labels Jiao, Kang, and Zhen name three of the traditional 28 celestial lodges; Kulou names a neighboring asterism. Ancient coordinates are quoted in du, whose scale differs slightly from the modern degree. The axes give modern right ascension and declination; RCW 86 is marked by a cross, and A, B, and C use distinct enclosed symbols.}
\label{fig:nanmen}
\end{figure}

The \textit{Kaiyuan Zhanjing} places this star at ``14 du in Zhen, 130 du from the north pole,'' whereas the \textit{Xu Hou Han Shu} gives ``4 du in Zhen, 140 du from the pole.'' Here, `du' is the traditional Chinese angular unit that equals 0.9856 modern degrees. The first coordinate is measured eastward along the celestial equator from the meridian of the lodge's determinative star, while the second is angular distance from the north celestial pole. A determinative star defines the reference meridian for one of the traditional 28 celestial lodges. Reconstructed for the adopted observational epoch of the Shi-school catalog, approximately 100 BCE \citep{Maeyama1976,Sun1997,Ahn2020,YangChu2025}, the two positions correspond to points A and B in Figure~\ref{fig:nanmen}. Point B lies near $\beta$ or $\alpha$ Cru, with a possible partner to be sought near $\alpha$ or $\beta$ Cen (\citealp{YangChu2025}). Identification also requires accounting for the catalog's systematic errors. Previous analyses found a systematic offset of approximately $-1^\circ$ in polar distance, with a residual standard deviation of approximately 0.44$^\circ$ (\citealp{Maeyama1976}; \citealp{Sun1997}; \citealp{YangChu2025}). Under the error convention adopted here, the offsets between point B and these candidate stars do not match the catalog-wide pattern: the discrepancy exceeds twice the residual standard deviation.

\citet{YangChu2025} identified 13 entries in this catalog displaced by an exact multiple of ten du or by an entire lodge and proposed corresponding emendations. Following this approach, we consider emending Nanmen's coordinate from ``4 du in Zhen'' (\zh{{\rareCJKfont 軫}四度}) to ``4 du in Jiao'' (\zh{角四度}), replacing one lodge name with another. The resulting position, point C in Figure~\ref{fig:nanmen}, lies approximately 1$^\circ$ north of $\beta$ Cen and agrees more closely with the systematic offset adopted for the catalog as a whole. This agreement supports the proposed emendation.

The identification can also be compared with the roughly contemporary\textit{ Shiji} (Records of the Historian), juan 27, the \textit{Tianguan Shu} (Treatise on the Celestial Officials). Immediately after its discussion of the lodge Kang, this text states: ``South and north of it are two large stars, called Nanmen.'' Kang thus provides a positional reference. The bright pair $\alpha$ and $\beta$ Cen lies south of Kang and is compatible with that reference. The wording ``south and north,'' however, is difficult to interpret here. On paleographic grounds, we propose emending nanbei (\zh{南北}, ``south and north'') to nanbi (\zh{南比}, ``[two stars] side by side to the south'').

\begin{figure}[tbp]
\centering
\includegraphics[width=0.67\linewidth,height=0.76\textheight,keepaspectratio]{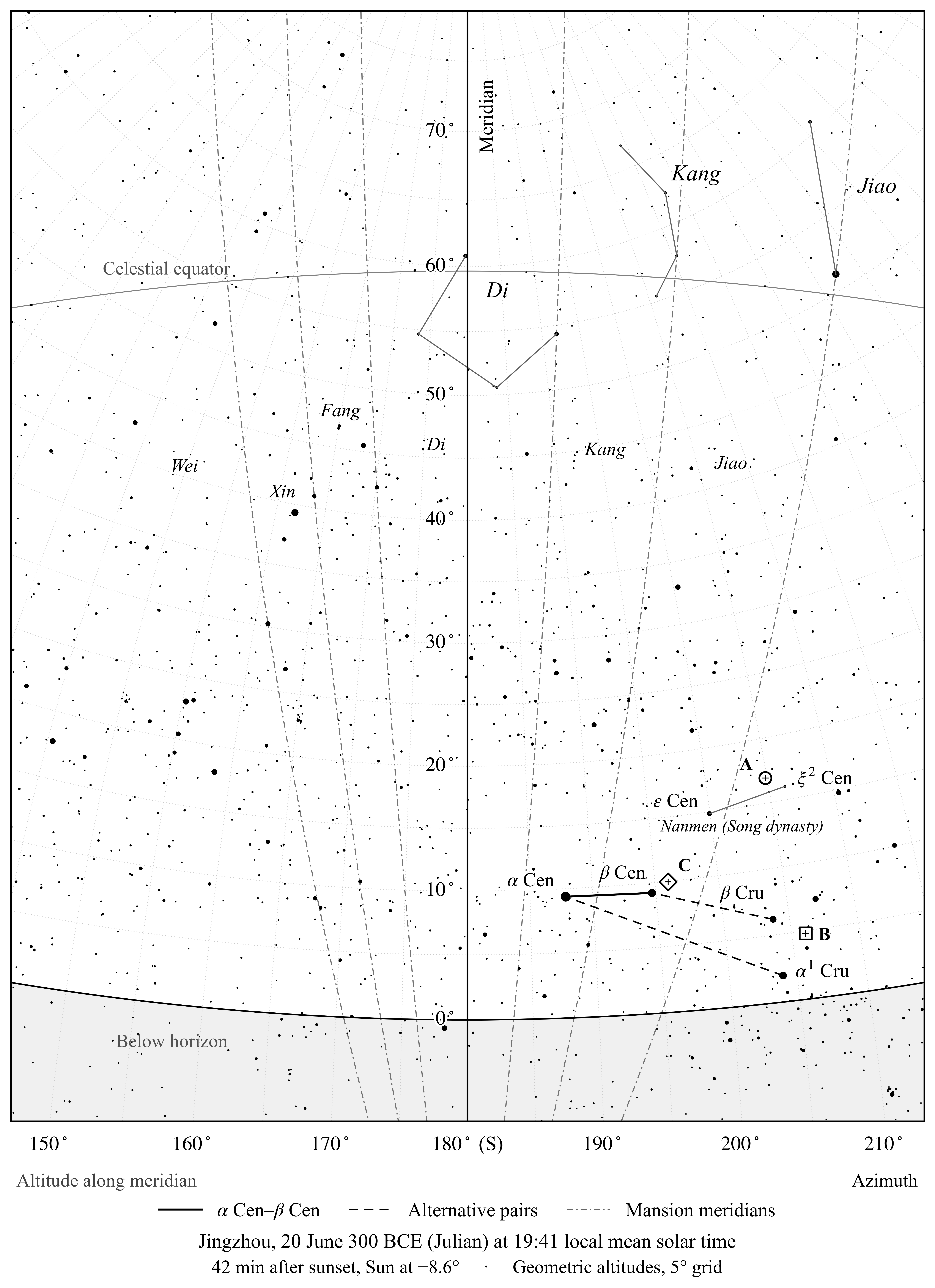}
\caption{Reconstruction of ``Nanmen is aligned at dusk'' in the Tsinghua manuscript \textit{Sishi} for 300~BCE June~20 (Julian calendar) at 19:41 local mean solar time, 42 minutes after sunset. The \textit{Sishi} originated in the state of Chu, but the exact observing site is unknown. We therefore follow \citet[p.~31, n.~4]{Ma2024Sishi} and \citet[p.~177]{Jia2026Sishi} in placing the observer at present-day Jingzhou, Hubei ($30^\circ20^\prime$~N, $112^\circ11^\prime$~E), in the heartland of Chu. The solid black line joins $\alpha$ and $\beta$ Cen. Dashed lines mark alternative pairs involving Crux. Geometric altitudes are shown without refraction. Visibility in twilight is not modeled.}
\label{fig:sishi}
\end{figure}

A different test is provided by \textit{Sishi} (The Four Seasons), a text among the Tsinghua bamboo manuscripts published in \textit{Qinghua daxue cang Zhanguo zhujian}, volume 10 (Warring States Bamboo Manuscripts in the Tsinghua University Collection; \citealp{Tsinghua2020}). The text describes seasonal changes through the orientations of asterisms. For the tenth day of the midsummer month, it states ``Nanmen is aligned at dusk'' (Nanmen hun zheng); for the seventeenth day, it records ``the Sun reaches its northern limit,'' that is, the summer solstice. The first statement can therefore be read as describing the sky at dusk seven days before the solstice. We reconstruct this configuration around 300 BCE, taking hun, ``dusk,'' according to traditional Chinese records, to mean 2.5-3 ke (approximately 35 to 42 minutes) after sunset. As shown in Figure~\ref{fig:sishi}, on 300 BCE June 20 at 19:41 local mean solar time, 42 minutes after sunset, $\alpha$ and $\beta$ Cen are near upper culmination: the left-hand star is less than 8$^\circ$ in azimuth from the meridian, and the line joining the two stars is approximately horizontal. This configuration agrees with the directional relationship suggested by zheng, ``aligned,'' and with the identification criteria of \citet{Zhao2006}. The other pairs shown in the figure give less favorable orientations and larger differences in altitude.

Taken together, the coordinate variants, stellar brightnesses, and seasonal orientations favor $\alpha$ and $\beta$ Cen as the constituents of Nanmen in Han dynasty. The combinations $\beta$ Cru--$\beta$ Cen and $\alpha$ Cru--$\alpha$ Cen remain alternatives. Because chu Nanmen zhong does not specify precise coordinates, we allow the search region to include both the asterism and its immediate surroundings. The regions associated with the three identifications overlap substantially.

RCW 86 lies near these candidate pairs. If chu Nanmen zhong refers to the asterism and its immediate surroundings, RCW 86 is positionally acceptable under all three reconstructions. From the high shock velocity inferred from X-ray synchrotron emission, \citet{Vink2006} argued that RCW 86 is a young remnant consistent with the 185 CE event. \citet{Badenes2007,Williams2011,silvestri2026ApJ} and \citet{Broersen2014} proposed an origin in a Type Ia supernova expanding within a bubble excavated by the progenitor's wind, but \citet{Brantseg2014} argues for a core-collapse supernova, and the origin remains undecided \citep{chen2026}. We discuss several light curve options in Sect.~\ref{sec:lightcurve}.

\section{Visual Appearance}
\label{sec:appearance}

\subsection{Reconstructing the Brightness Evolution ``[displaying] the five colors; [it was] xi (`joyful'), nu (`angry'), and gradually became smaller.''}

The paired terms xi and nu (\zh{喜}\zh{、}\zh{怒}), literally ``joyful'' and ``angry,'' are among the more difficult expressions in the 185 CE record. \citet{Ho1962} and \citet{Clark1977} rendered them as ``fluctuating'' and ``scintillated,'' respectively, emphasizing changes or flickering in the stellar light. \citet{Huang1989} drew attention to their technical use for the color and rays of celestial objects and attempted to estimate the guest star's brightness by comparison with planetary descriptions. However, using the same term for different objects does not imply equal apparent magnitudes. Xi and nu may provide clues to visual appearance and brightness evolution, but they are not fixed photometric categories.

These terms must be understood within the practice of Chinese celestial divination. Stellar brightness was an important object of observation, and xi and nu were qualitative classifications assigned to the observed appearance. In the same section of the \textit{Yisi Zhan} (juan 3, section 16), the Tang court astronomer Li Chunfeng (602-670 CE) explained:

\begin{quote}
``Xi means that the light and color are lustrous and harmonious, an image of virtue, rewards, celebration, and joy. Nu means that the rays are strong and the color deep, large [in appearance], and without luster, an image of rebellion, punishment, warfare, conflict, and abnormality.''
\end{quote}

Xi thus emphasizes a gentle, lustrous appearance, whereas nu emphasizes strong rays and a deep, unlustrous color. The terms describe visible properties while also associating them with contrasting prognostications. The injunction in the \textit{Hetu} (River Chart tradition) of the 1st century, ``one must examine xi and nu to determine good or ill fortune,'' makes this connection explicit. Within this classificatory scheme, xi and nu represent opposing states.

In this context, xi, nu, and shao xiao (\zh{稍小}, ``gradually became smaller'') in the guest star record are best considered together. Xi and nu describe different appearances, while shao xiao indicates a gradual weakening. Reading the three expressions as a summary of successive states is therefore more coherent than treating them as simultaneous, static descriptions. We interpret the account as describing a guest star that initially appeared lustrous and gentle, subsequently developed stronger rays, and finally faded. Observers may also have revised their judgments on the auspicious/inauspicious properties as its appearance changed.

On this reading, the object continued to brighten after its discovery, so maximum light occurred after 185 December 7 CE. In all scenarios of supernova light curves, it is possible that the supernova brightens in the first days or two weeks after the discovery; see \citet{Zhang2016} for the SN 2011fe, which is also of type Ia (like the spectrum of RCW 86 suggests for SN 185 CE). This ordering follows from the text's proposed temporal reading. The record gives no duration for any stage, and the terminology does not determine either a peak magnitude or an exact date of maximum.

\subsection{Size ``as large as half a yan'' (\zh{大如半筵})}

The expression ``as large as half a yan'' (\zh{大如半筵}) raises questions of both textual transmission and material meaning. A yan (\zh{筵}) is a mat used for sitting or reclining. \citet{XiBo1965} proposed reading the character as ting (\zh{{\rareCJKfont 筳}}), which they interpreted as a bamboo counting rod, and used this object to explain the reported apparent size. \citet[296]{Huang1989} compared textual variants and descriptions such as ``like a xi (\zh{席}, also mat)'' and ``like half a xi,'' rejected the emendation, and estimated an angular extent of approximately 4.5$^\circ$ (nine full moon widths) by assuming that a yan measured nine ancient chi and that one chi corresponded to approximately 1$^\circ$ in visual sky measurements. \citet{ZhaoShi2002} also rejected the emendation but discussed a mat seven chi long. \citet{Zhao2006} instead proposed interpreting the expression through a yanchuang, a mat-covered couch or bed, for which the dimension represented by ``half a yan'' would not exceed 30--50 cm. The latter two studies emphasized the possibility of metaphor or exaggeration. Different physical objects and modes of comparison do not yield a single, directly measurable angular diameter.

A separate issue is which part of a comet a comparison introduced by `da ru' (\zh{大如}, ``as large as'') describes. We searched the 1897 comet records in \textit{Zhongguo Gudai Tianxiang Jilu Zongji} (A Comprehensive Collection of Ancient Chinese Astronomical Records; \citealp{BAO1988}). Of these, 51 records contain 63 occurrences of `da ru'. Descriptions of the head and tail commonly operate at different levels. Three types can be distinguished: ($i$) the head is mentioned (sharply), and only the tail is described with `da ru'; ($ii$) only the head is subject to the qualifier `da ru'; or ($iii$) the comet is reported as an amorphous areal appearance without distinguishing head and tail (like the case of 185 guest star, if it was a comet). The linear terms in these reports use traditional metrological vocabulary: chi is conventionally translated as a ``foot,'' cun is one-tenth of a chi, and zhang is ten chi.

The third type suggests that `da ru' can describe an entire comet when the object is short, its head and tail are poorly differentiated, and its overall image is approximately circular or elliptical. For an obviously elongated comet, the construction generally describes the main body, with the tail treated separately. When an extended comet is compared as a whole with a familiar object, the comparison usually involves a similarly elongated form, such as a writing brush or a broom.

For the 185 CE guest star, ``half a yan'' would correspond to 3.5$^\circ$--4.5$^\circ$ under the proposed conversions. A comet with a very large tail might fit this description. Yet two arguments stand against interpreting it as a comet: first, the record suggests the object appeared and disappeared in Nanmen, and a comet would have moved far within eight months.
Second, if the object were a comet of this extent, we would expect an obviously elongated appearance, for which ``half a mat'' would be an inappropriate comparison for the whole. If `da ru' instead referred only to the cometary head, the inferred size would be as difficult to accept as a supernova appearing ``as large as half a mat.'' We therefore interpret ``half a mat'' as an exaggeration or metaphor.

Concluding, the expression ``as large as half a mat'' consequently does not distinguish a supernova from a comet. We assume that it was a stellar transient and not a comet.

\section{Statements on the Light Curve}
\label{sec:lightcurve}

\subsection{The Year of Disappearance and the Test Dates}

The guest star disappeared in ``the sixth month of hounian,'' but the year denoted by `hounian' (\zh{后年}) remains disputed. \citet{XiBo1965}, \citet{Clark1977}, and \citet{Stephenson2002} interpreted it as the year after next, corresponding to 187 CE. \citet{Huang1989} and \citet{Chin1994}, drawing on Han-period usage, instead interpreted it as the following year, 186 CE. \citet{Zhao2006} questioned the latter reading. The one-year difference between these interpretations substantially changes the duration over which the guest star must have remained visible.

Texts close in date to the record support the ``following year'' interpretation. In his commentary on the \textit{Zuo Zhuan} (Zuo Tradition) phrase ``you will be relieved when the melons ripen,'' the Eastern Han scholar Fu Qian glossed the time as ``the melon season of `hounian','' referring to relief from garrison duty when the melons ripened the next year. A compilation of commentaries also cites Zheng Xuan's gloss of ``next year's crops'' in the\textit{ Zhou Li} (Rites of Zhou) as ``the crops of `hou-sui','' in which `sui' equals  `nian'. Our search of the \textit{Sanguo Zhi} (Records of the Three Kingdoms), including collated textual variants, identified six relevant occurrences of `hounian'. Three support the ``following year'' reading; the other three do not provide secure independent dates with which to determine the interval. For example, the biography of Cui Lin in juan 24 reports that Meng Kang recommended him in the first year of the Jingchu era (237 CE), followed by the statement that he became Minister of Works in `hounian'. The annals of Emperor Ming in juan 3 date Cui Lin's appointment to the eleventh month of the second year of Jingchu (238 CE). Fu Qian and Zheng Xuan lived in the late Eastern Han, the period of the 185 CE guest-star record, and the \textit{Sanguo Zhi} was compiled close in time to Sima Biao's \textit{Xu Han Shu}. These examples show that `hounian' cannot be assigned the fixed modern Chinese meaning ``the year after next'' without regard to historical usage. We therefore favor the third year of the Zhongping era, 186 CE.

Under this interpretation, ``the sixth month of hounian'' corresponds to 186 July 5 CE--August 2. If the account is taken to imply that the guest star remained visible until the beginning of that month, July 4 can serve as a test date. The reported month of disappearance, however, does not establish the exact date of the last sighting. Persistent cloud cover, for example, could have delayed confirmation of the disappearance by several days. We therefore also consider June 29, five days earlier, as a sensitivity test. Both dates are assumptions used to evaluate observing conditions, not independently established dates of the last observation. All converted calendar dates in this paper are given in the Julian calendar.

\subsection{Peak Brightness}

Following the identification of RCW 86 (\citealp{Clark+Steph1975}) for the phenomenon, \citet{Schaefer1993b} computed visibility constraints. He noted that the disappearance date could impose a demanding brightness constraint. Adopting relatively strong extinction and a simplified naked-eye daylight threshold, he obtained a required apparent magnitude of approximately $-$11 (almost as bright as the full moon). He also discussed adjusting the extinction coefficient but did not present a complete time-dependent calculation of sky brightness or a systematic comparison of atmospheric conditions. \citet{Schaefer1996} subsequently adopted an emendation that changed the disappearance month from the sixth to the fifth lunar month; the resulting less restrictive constraint does not apply directly to the dates considered here. We still performed a similar analysis, but it requires the input of a specific light curve model. Varying the model \citep{Zhang2016} in addition to the parameters \citep{Helder2013,Branch1992} would result in an even larger margin of error, and we consider it beyond the scope of this paper (which aims at presenting a new analysis of the historical record under the modern lens).

Here we present two different methods to estimate the peak brightness, which kindly yield the same result.

\subsubsection{Brightness Estimate from Naked Eye View}

The information from the historical record is only that the object shone brightly and was recognised although it was very close to the local horizon, and visible despite the blurring in a humid, dirty atmosphere. That means it must have had negative magnitudes. This conclusion is supported by the report of ``five colours'', as bright stars (like Sirius) sparkle vividly in a turbulent atmosphere.

The reported date of disappearance close to the Sun requires twilight visibility. Historians rely on \citet{Schoch1924}'s considerations of the \textit{arcus visionis}, the angular separation of the Sun below and a star above a local horizon, to judge whether a star is visible in twilight. Of course, the \textit{arcus visionis} depends on the geographical latitude. The rule of thumb is that an object is visible in twilight (with the Sun at altitude $-12^\circ$) when it is as high above the horizon in degrees as it is bright in Vmag. Example: an object of 1 mag would be visible 1$^\circ$ above the horizon. In a dirty, humid atmosphere, it would blur and even become invisible at higher altitudes. That means the object was still at least 0 mag bright (as bright as Alpha Centauri) when it became invisible. This assumption is supported by simulations of the atmosphere with Stellarium \citep[v26.3]{Zotti2020}: all three atmospheric models (Preetham, MySky and Lightweight) with an extinction coefficient k=0.2 reveal the same result (Preetham seems to fit best the visual impression). The simulated SN at $-0.5$~mag is visible up to an extinction coefficient of 0.25.

In early July 186 the position of the identified SNR RCW 86 was roughly 1 to $2^\circ$ above the local horizon and visible for roughly half or a quarter of an hour after sunset; in the example by \citet{Schaefer1993a}: On 1 July 186 CE at Luoyang ($34^\circ 40^\prime$~N), the apparent altitude of RCW~86 (including atmospheric refraction) was $1^\circ$ at 15~minutes after sunset and $22^\prime$ at 30~minutes after sunset. So, the suggested scenario of a supernova next to Alpha Centauri that was visible from December 185 to July/August 186 CE makes sense.

If the object was even 0 mag (or brighter) when it vanished eight months after its appearance, this implies a magnitude of $-6$ at the beginning for a supernova, or at least $-2$ mag for a slow nova, see  \citet[fig. 15.5, p.\,248]{HoffmannVogt2021} based on data in \citet{Strope2010a}.

\subsubsection{Computation with Distance Modulus}

\begin{figure}[tbp]
\centering
\includegraphics[width=0.74\linewidth,keepaspectratio]{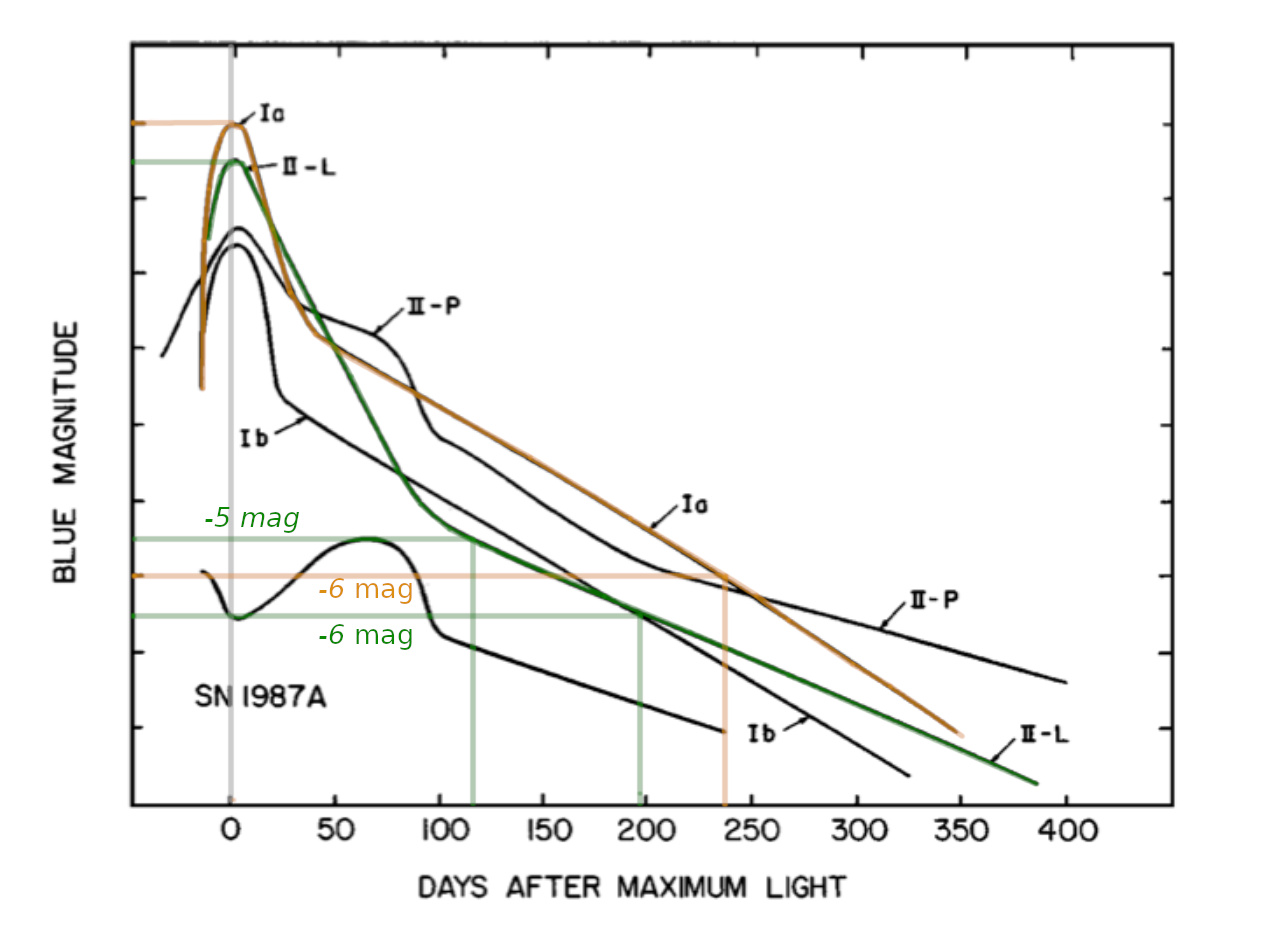}
\caption{Schematic light curves for SNe of Types Ia, Ib, II-L, II-P, and SN 1987A \citep{Wheeler1990}. The curve for SNe Ib includes SNe Ic as well, and represents an average. For SNe II-L, SN 1979C and SN 1980K are used, but these might be unusually luminous. Note that all SN light curves start (SN becomes visible) prior to peak brightness (gray line), but for Type II-P this time interval is larger than the others. Reproduced with permission from ``Introduction to Supernovae'' by J.~C. Wheeler, in \textit{Supernovae}, edited by J.~C. Wheeler, T.~Piran, and S.~Weinberg. Copyright \textcopyright{} 1990 World Scientific Publishing Co. Pte. Ltd. The colored highlights, guide lines, and magnitude labels were added by the present authors.}
\label{fig:sn-lightcurves}
\end{figure}

Supernovae light curves have always the same shape (see Fig.~\ref{fig:sn-lightcurves}, adapted from \citealp{Wheeler1990}), which suggests that a supernova of Type Ia declines by 6 mag within eight months, and a core-collapse supernova of Type II-L declines by 5 mag in four months and by 6 mag in 200~days (not yet seven months).

As standard candles, originating from white dwarfs of 1.4 solar masses, Ia-type supernovae have an absolute peak magnitude of $-$19.3 mag. Type II-L supernovae have absolute magnitudes of $-17$ to $-19$~mag.

The distance of RCW 86 is measured at 2.5 kpc (SNR catalog by \citealp{Ferrand2012}), and we assume an interstellar V-band extinction of 1.7 mag \citep{Leibowitz1983,Williams2011,Helder2013}. Then, distance modulus $m-M=5log_{10}250=11.99$ yields an apparent brightness of:

\begin{eqnarray}
    m &= -19.3 + 11.99 + 1.7 &= -5.61 ~\textrm{(brighter than Venus for Type Ia).}\\
    m &= ^{-19}_{-17} + 11.99 + 1.7 &= ^{-5.31}_{-3.31} ~\textrm{(Venus/ Jupiter brightness for Type II-L).}
\end{eqnarray}

\begin{figure}[tbp]
\centering
\includegraphics[width=0.97\linewidth,height=0.76\textheight,keepaspectratio]{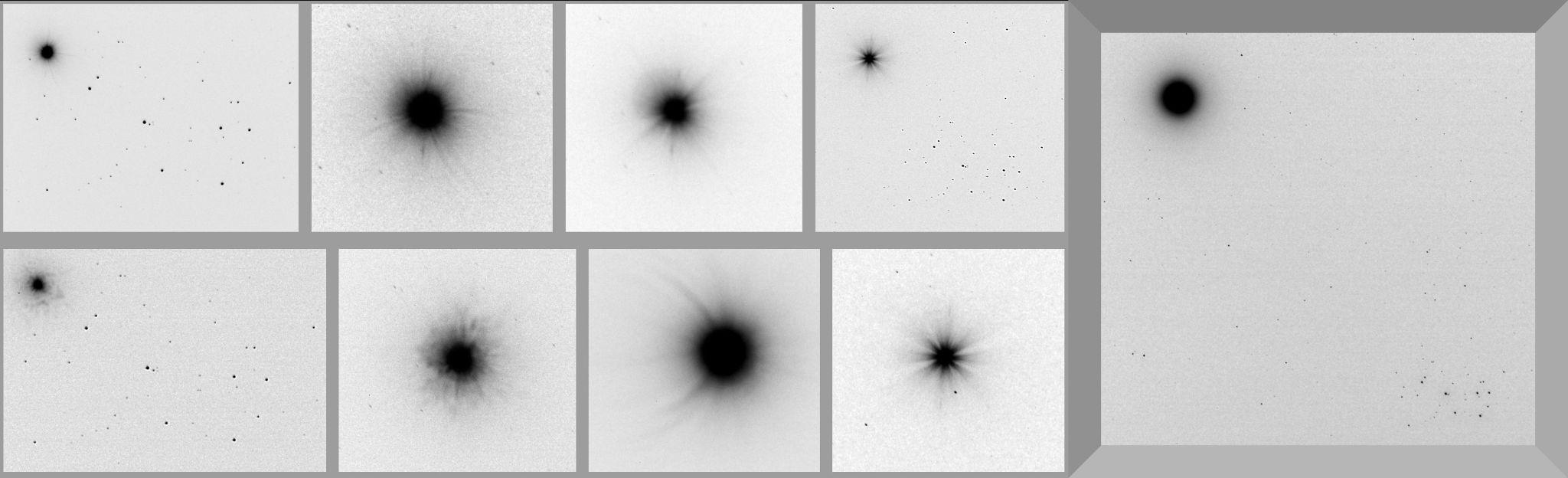}
\caption{Venus and the Pleiades, April 2020, taken with a Canon EOS camera in Jena (Germany) by SMH. The conjunction was observed \ensuremath{\sim}30$^\circ$ above the local horizon, and it is obvious that Venus ($-4.5$ mag) is blurred and shows rays and horns, while the much fainter stars of the Pleiades ($+3$ mag) appear as clear dots. As a planet of the solar system, Venus is not distant enough to sparkle in many colors, but a supernova would.}
\label{fig:venus}
\end{figure}

An object of this brightness would definitely sparkle remarkably ``in five colors'' or more close to the horizon. In humid, dirty Chinese summer skies, it would appear blurred and certainly show incredibly long rays (see Figure~\ref{fig:venus}).

If the maximum magnitude was roughly $-5.6$ to $-3.3$ in late December 185~CE, the date of disappearance around 1 July 186 ($\sim190$~days later) is compatible with the standard light curve for Type II-L supernovae, which predicts that the SN of apparent $-5$ mag falls fainter than 0 mag after \ensuremath{\sim}120 days and fainter than $+1$ mag after 200 days. A type Ia supernova would decline by 5 to 6 magnitudes only after 200 to 250~days; a plateau-supernova (Type II-P) would be visible again after the daylight period of this section of the sky.

Vanishing brightness of $+1$ mag would still be as bright as Saturn and brighter than our Pole Star, but close to the local horizon in Chinese hazy summer skies, this will be invisible. Furthermore, 7 to 8 months after the appearance in December, this area of the sky rises and sets with the Sun and is invisible.

This would imply that the invisibility was caused by the declining light curve only. It was not due to the object becoming invisible in daylight or terrestrial weather conditions, as it became invisible slightly before the part of the sky was in daylight.

\subsection{Shape of the Light Curve: Could it be a nova rather than a supernova?}

Regarding the astrophysics of the suggested supernova, there are some inconsistencies: the SNR catalog of the University of Manitoba \citep{Ferrand2012} lists a stellar system inside the nebula RCW~86: a binary consisting of a neutron star and a Sun-like main-sequence star polluted by calcium-rich SN ejecta \citep{Gvaramadze2017}.
On the one hand, the neutron star is clearly the result of a supernova whose progenitor star must have been a star with multiple solar masses (likely more than $8~M_\odot$). On the other hand, this supernova cannot have caused the nebula RCW~86, because it is classified as a remnant of a supernova of Type Ia \citep{Williams2011}. That means the progenitor of RCW~86 was a white dwarf of $1.4~M_\odot$ in a cataclysmic system, and the supernova disrupted the white dwarf. As such a supernova (Type Ia) is caused by mass transfer onto the white dwarf; nova eruptions prior to the supernova are plausible. However, nova eruptions brighten the star less than a supernova (by definition) and might have remained unobserved in China because the system was close to the local horizon. They must also have occurred millennia earlier.

We see three options to resolve this inconsistency: Either the system was triple in the past and produced two supernovae, or the known binary is unrelated to the nebula, or RCW~86 is not the remnant of a Type~Ia supernova. Either case is beyond the scope of our paper; we explain our view to help plan further observations/ data acquision.

\paragraph{Triple?} The unlikely but thinkable scenario of a triple system consisting of one Sun-like and two massive stars, one above and one below $8~M_\odot$. A neutron star is the remnant of a star with more than $8~M_\odot$ that developed first, went supernova, and left a neutron star behind. The remaining binary of two main-sequence stars (less than $8~M_\odot$) must have been an unequal pair with one more massive than the other. The more massive one developed faster, exhaled its outer atmosphere, and left a white dwarf behind. Its orbit must have been close enough to allow mass transfer, and after a phase of dwarf novae (perhaps even novae), it went supernova, too, but was completely destroyed. In this case, the formerly triple system must have experienced two supernovae, and the older SNR remains yet unidentified -- as well as potential hypothetical nova shells. This would suggest that observations would need to search for unknown nebulae in this area.

\paragraph{Type~Ia SN?} The proposal that RCW~86 is the remnant of a Type~Ia supernova seems to be controversial \citep{chen2026,silvestri2026ApJ}. Spectral features like K-shell emission from low-ionized iron seem to support it \citep{Vink1997,yamaguchi2011}, but hydrodynamic simulations showed deviations from the simple standards: \citet{Badenes2007} compared SNR simulations to observational data of known young Type Ia SNRs in our Galaxy, the Large Magellanic Cloud, and M31. They conclude that the SN that produced RCW~86 must have been an explosion into a cavity formed by the (cataclysmic) progenitor wind. \citet{Williams2011} agree with the bubble-model parameters of \citet{Badenes2007}'s outflows from a single-degenerate Type Ia supernova and suggest searching for the white dwarf's former companion star, or the light echo of RCW~86, to obtain the SN spectrum itself. \citet{rest2009,rest2014} announce a survey of such echoes, including RCW~86, but no results are findable, suggesting that observation time was not granted. \citet{Brantseg2014} start their abstract with the sentence `Despite intensive study in recent years, the nature of the progenitor system and explosion type of the galactic supernova remnant RCW 86 remains uncertain.' and suggest that it resulted from a core-collapse supernova, based on new Chandra observations. This would explain the neutron star inside the nebula easily and without the necessity of a triple system and double SN. However, \citet{chen2026} again favor the Type Ia-scenario in a cavity.

To exclude a nova causing the guest star in 185, we need to search for candidates of slow novae, i.\,e., symbiotic stars, in the search field around Alpha and Beta Centauri. Fast and very fast novae would not be visible for \ensuremath{\sim}190 days (\citealp{Strope2010a}, \citealp{HoffmannVogt2021}). Because slow novae generally have smaller amplitudes (mag) than fast novae, the permitting system needs to be brighter in quiescence to become visible during eruption. Very optimistically (to avoid cutting off an object unnecessarily), \citet{HoffmannVogt2020a} set the quiescence brightness threshold to 12 mag for Z And-stars and 18 mag for other CVs. With a typical nova amplitude of 13 mag for CVs and possible (but rare) amplitudes of 16 (in one case even 18) mag in V (cf. \citealp[248, fig. 15.5]{HoffmannVogt2021}), a nova eruption on the star's surface could flare it up to naked-eye visibility: 18 mag in quiescence plus 16 mag amplitude would result in a ``new star'' as bright as our north star. Because the object that caused the ``new star'' in 185 CE is always close to the horizon, mere visibility (e.\,g. 2~mag in V) is not sufficient in that case. We need an object that can flare up to negative magnitudes (at least $-2$ mag). Novae show an antiproportional amplitude--speed relationship, i.\,e. the higher the amplitude, the faster the decline. Our guest star declined slowly, but slow novae have smaller typical amplitudes than fast ones. With typical amplitudes of slow novae of about 7.2 to 9.5 mag and the highest ever observed of 11.2 mag, the progenitor's quiescence brightness must have been at least 9.5 mag, or, more likely, in the visible realm of 5 to 7 mag.

The new identification of the Nanmen constellation with Alpha and Beta Centauri at the time of appearance yields a new search field with a 4$^\circ$ radius around the star HIP 70074. We follow the general approach of \citet{Hoffmann2020} to find possible counterparts of historical guest stars among all sorts of eruptive variables.

\paragraph{Nova candidates.} The Variable Star Index (VSX) registers 49 cataclysmic variables in that area; among them, nine known novae, with V1369 Cen the brightest one. It reached 3.3 mag at its peak in 2013 and was then visible to the naked eye, but as a fast nova (NA-type). With the known peak variability of 2 to 4 mag in recurrent novae \citep{HoffmannVogt2022}, this star is not totally excluded (due to the error bars) but is unlikely to have produced a $-2$ mag ``new star'' in 185 CE. The bright dwarf nova ASASSN-21iy currently erupts to peaks of 11.2 mag and is classified as a SU UMa-type dwarf nova with superhumps. If it erupted as a nova \ensuremath{\sim}1800 years ago, it could have reached naked-eye visibility, but only a small chance of negative magnitudes. All other CVs in this area are too faint.

As of 2026, four symbiotic stars are registered in the VSX in this search field, with V0417 Cen the brightest one; it is of Z And-type and varies between 10.8 and 12.9 mag in V. All others are much fainter (dimmer than 12 mag). Given the constraints of our brightness estimate based on typical amplitudes of slow novae from symbiotic systems (that the quiescence magnitude should better be between 5 and 7 mag), we conclude that there is no nova candidate known in the current star catalogs. The hypothesis of a supernova is more likely.

\paragraph{Supernova candidates.} For the sake of completeness, we also searched for known SNRs in this search field using the Simbad database, which resulted in a list of eight SNRs and a pulsar. PSR J1420-6048 and SNR G312.4-00.4 (50000 years) are too old, and no age estimate is given for G310.5+00.8, G308.73+01.38, G311.3+01.1, G311.5-00.4, G311.5+00.0, G312.65+02.87, G312.5-03.0, G315.4-00.3, or G315.1+02.7.

According to the SNR catalog of the University of Manitoba \citep{Ferrand2012}, the only interesting alternative to RCW~86 (G315.4−2.3 could be G311.5-00.3, whose age estimate is between 2500 and 9800 years. It is likely too old for the event only 1800 years ago, but considering the error bars of these estimates (the age estimate for RCW~86 is 2000 to 12400 years), it is not excluded. Further observation would be needed to determine whether the event could instead have been caused by G311.5-00.3, south of Beta Centauri (which is, by the way, not in the lunar mansion of Kang), rather than RCW 86 southeast of Alpha Centauri. In any case, this would not change the visibility of SN 185.

\paragraph{Conclusion.} Although a nova is not excluded from the reading of the record, there are no reasonably bright counterparts for such a bright slow nova found in this area of the sky. This results in a supernova light curve rather than a nova light curve.

\section{Conclusions}
\label{sec:conclusions}

Our reassessment of the 185 CE guest star combines the context of early astronomical terminology, the reconstruction of Nanmen, and naked-eye visibility. `Appeared within Nanmen' does not establish motion or locate the object at the geometric midpoint of the asterism. The terms `xi' and `nu' describe light, color, radiance, and their astrological interpretation; they are not fixed magnitude classes. `As large as half a mat' likewise provides no unique angular diameter or measure of brightness. These findings weaken the lexical arguments previously advanced for a comet. The absence of explicitly recorded motion, the extended visibility interval, and disappearance when the light curve predicts it to fall below the visibility threshold near the horizon (which coincides with the season when Nanmen becomes unobservable) favor a supernova interpretation. A slow nova is also not excluded from the observational data, but it seems unlikely because no convincing counterpart is known (and at that brightness, it likely would have been discovered already). Among the usual supernova light curves, the core-collapse Type II-L would fit best the reported duration of visibility, but the thermonuclear Type~Ia remains also possible. More observational data (e.\,g., spectroscopic analysis or search for the light echo) is required to decide.

Reading `xi,' `nu,' and `gradually smaller' as successive states permits a brightness maximum after discovery. This is usual for supernovae and agrees with the date of disappearance between 186 June 29 and July 4 (five days are the common error bar for twilight observations in ancient astronomy two millennia ago).

Catalog variants and the reconstruction of seasonal observations favor $\alpha$ and $\beta$ Cen as the members of Nanmen over combinations of one of these two with stars in Crux. Yet, we searched in the entire area (also the larger one) in two search fields for alternative SNRs and hints on hypothetical novae with RCW~86 still the best fit. RCW 86 is positionally compatible with the asterism and observable in Chinese summer skies until the reported date of disappearance.

\begin{acknowledgements}
This work was supported by the National Natural Science Foundation of China
(Young Scientists Fund (Category C), grant No. 12603103).
Also, we thank our reviewers for their suggestions to improve the readability of our contribution.
\end{acknowledgements}

\appendix
\renewcommand{\theequation}{\Alph{section}\arabic{equation}}
\section{Parameters and Scope}
\label{app:parameters}
\setcounter{equation}{0}

\subsection{Search Fields for VSX and Simbad Query}
Simbad was queried twice: first only for the area of Alpha and Beta Centauri, second also for the area between them and Alpha and Beta Crucis. The queries were specified with the following parameters: \\
\begin{verbatim}
Field 1 ra>211 & ra<221 & dec<-57 & dec>-65 & otype = SNR\\
------------------------------------------------------------\\
Field 2 otype='SNR' & ra<211 & ra>185 & dec>-62 & dec<-58 \\
----------------------------------------------------------
\end{verbatim}

The Variable Star Index (VSX) was queried with the coordinates of the star HIP 70074 (RA/DEC $= 14\ 20\ 23, -60\ 53\ 23$) and then searched within a circle of $4^\circ$ radius.

\subsection{Calculation }

The visibility calculations adopt a site at Luoyang with latitude 34$^\circ$41$\prime$ N, longitude 112.45$^\circ$ E, and elevation 150 m, and an approximate target declination of $-$53.1$^\circ$ at the adopted epoch. The target position follows the geometric conditions of the reconstruction: its right ascension is fixed by requiring it to set at 19:37 local mean solar time on 186 July 4 CE, and is held unchanged for the two test dates. Solar positions are calculated with VSOP87. This setup is therefore a numerical realization of the adopted reconstruction, not an independent ephemeris verification of the coordinates of the center of RCW 86. The observing window is restricted to times when the target's apparent altitude is at least 0$^\circ$ and the geometric altitude of the solar center is at most 0$^\circ$. We assume standard atmospheric refraction and a level, unobstructed horizon, and neglect moonlight and artificial illumination.

Following the vertically stratified atmosphere and sky-brightness model of \citet{Schaefer1993a}, the molecular-scattering and ozone extinction coefficients are fixed at 0.1047 and 0.031 mag airmass$^{-1}$, respectively. The aerosol coefficients are 0.01, 0.05, 0.10, and 0.2643 mag airmass$^{-1}$; summing the three components gives the total coefficients. The molecular and aerosol scale heights are 8.2 and 1.5 km, respectively, the ozone layer is placed at 20 km, and the natural night-sky background coefficient is 180 nL, where nL denotes nanolamberts, a unit of luminance. Extinction, sky brightness, and the photopic detection threshold are evaluated as functions of time using Equations (3), (8), (10), (15), and (34) of \citet{Schaefer1993a}, with a 50\% detection probability defining marginal visibility. The same prescribed parameters and criterion are used for the two dates, with the aerosol coefficient varied between the stated atmospheric scenarios.

The Type Ia template light curve is taken from Table 2 of \citet{Zhang2016}. An uncertainty-weighted local linear fit to 13 V-band measurements between 171 and 215 days after B-band maximum gives V = 15.376 mag at 190 days after B-band maximum and a decline rate of 0.0164 mag day$^{-1}$, with an rms residual of approximately 0.033 mag. Thus, within the fitted phase interval,

\begin{equation}
V_{\mathrm{fit}}(\varphi_B)=15.376+0.0164(\varphi_B-190)\ \mathrm{mag}.
\label{eq:fit}
\end{equation}

Here $\varphi_B$ is the phase in days after B-band maximum. The relative magnitude is normalized to the reported V-band maximum of 9.99 mag, while the template model's peak absolute magnitude is set to $-$19.3 mag. Adding the distance modulus and interstellar extinction then gives $m_0$. The measured peak absolute V magnitude reported for SN 2011fe, approximately $-$19.17 $\pm$ 0.19 mag, must be distinguished from the normalization adopted here.

The baseline discovery threshold corresponds to approximately 14.94 days before B-band maximum. Because V-band maximum follows B-band maximum by approximately 1.94 days, we describe the inferred V-band maximum as occurring near December 24. The parameter-range comparison allows discovery to occur 0--18 days before B-band maximum, corresponding to V-band maxima approximately between December 9 and 27. \citet{Branch1992} quote an interstellar extinction of 1.8 $\pm$ 0.3 mag; we use their $\pm$0.3 mag uncertainty scale around our baseline value of 1.7 mag to define the range 1.4--2.0 mag. This range is therefore a sensitivity choice. The combinations of parameter endpoints do not incorporate the full systematic uncertainties associated with a source so close to the horizon and cannot be used to assign a statistical exclusion probability.

\section{Examples of Comet Descriptions}
\label{app:comets}
\setcounter{equation}{0}

Examples:

In the first type, the tail is explicitly the subject (and head not mentioned): in 1577, ``its extremity was as large as a flag''; in 1664 and 1903, ``its tail was as large as a broom''; and in 1744, ``its extremity was about six or seven cun long and as large as a brush handle.''

In the second type, In the second type, which accounts for the majority of the records examined here, \textit{da ru} describes the head, whether the referent is explicitly identified or inferred from context. Examples include ``a guest star as large as a plum … its rays extended two chi'' in 110 CE; ``its base(means head) was as large as the Moon,'' followed by a length of about seven chi, in 1066; ``as large as Saturn'' in 1231; ``the star was as large as a pellet'' in 1376; ``as large as a small cup, with a tail extending across the sky'' in 1577; ``as large as a dou [a dry-measure vessel], trailing a white tail several tens of zhang long'' in 1620; and ``its base was as large as a small wine cup'' in 1744. In these accounts, the comparison concerns the head, while rays or a tail may be described separately or left unmentioned.

In the third type, `da ru' describes the comet as a whole. Examples are ``as large as a hand; afterward it gradually lengthened, reaching more than one zhang'' in 565; ``white like fluffy wadding, as large as a dou … gradually lengthening to four zhang'' in 568; ``as large as a peach … gradually lengthening to about two chi'' in 574; and ``as large as a peach, shaped like fluffy wadding'' in 1021. These examples show that an object that later became elongated could initially be described through a size analogy for its main visible image. Such descriptions occur when the head and tail are not clearly differentiated, hence comparisons to fluffy fibers or bushy vegetation. The largest example in this category is the pengxing, or ``bushy star,'' of 148 BCE, described as ``as large as a vessel holding two dou.'' Following \citeauthor{Wang2008}'s (\citeyear{Wang2008}) treatment of traditional visual scales, this would correspond to approximately 1$^\circ$.

\end{document}